\documentclass[3p,times]{elsarticle}
\usepackage{amsmath,amssymb}
\usepackage{graphicx}
\usepackage{booktabs}
\usepackage[hidelinks]{hyperref}
\usepackage{lineno}
\usepackage{microtype}
\biboptions{sort&compress}
\newcommand{\Rec}{Re_c}
\newcommand{\Rez}{Re_c^0}

\journal{European Journal of Mechanics - B/Fluids}

\begin{document}
\begin{frontmatter}

\title{Onset of vortex shedding behind porous triangular cylinders: the role of orientation and bleed flow}

\author{Anirudh Kulkarni\corref{cor1}}
\ead{anirudh.kulkarni@sot.pdpu.ac.in}
\cortext[cor1]{Corresponding author.}
\address{Department of Mechanical Engineering, School of Technology, Pandit Deendayal Energy University, Gandhinagar 382426, Gujarat, India}

\begin{abstract}
Bleed flow through a porous bluff body delays the onset of vortex shedding. For porous rectangles, whose bleed leaves through a flat rear face, the delay scales with a Darcy number based on the body thickness. This study examines whether the scaling holds when the bleed leaves through inclined faces. The critical Reynolds number of porous isosceles triangles is determined from two-dimensional Darcy--Brinkman--Forchheimer simulations and the growth rate of small disturbances, for apex angles of $30^\circ$ to $120^\circ$ with the apex pointing upstream or downstream, Darcy numbers of $10^{-6}$ to $10^{-2}$ and a porosity of $0.9$. At $Da = 10^{-3}$ and for apex angles up to $90^\circ$, $1.8$ to $5.4$ times more fluid passes through the body with the apex downstream than with the apex upstream, yet the delay is comparable or smaller; for the $30^\circ$ triangle the critical Reynolds number changes by at most $1.1\%$, compared with $20.5\%$ when the apex points upstream. Most of the bleed of an apex-downstream triangle leaves near the front corners and is carried along the shear layers, outside the recirculation region. With the Darcy number based on the streamwise length, the onset shifts of the two orientations agree within $1.4\%$ for apex angles of $60^\circ$ and above wherever an onset is found; only slender triangles with the apex downstream depart from this scaling. Within the range studied, the location at which the bleed leaves the body is as important for the onset as its flow rate.
\end{abstract}

\end{frontmatter}


\section{Introduction}
\label{sec:intro}

Porous bodies such as windbreaks, patches of vegetation, filters and metal-foam heat exchangers let part of the oncoming fluid pass through them \cite{Castro1971,Rominger2011,Nicolai2020,Cicolin2024}. This fluid, the bleed, enters the wake, weakens the vortex street and can suppress it together with the fluctuating forces \cite{Castro1971,Steiros2021,Cicolin2024}. At low Reynolds number the flow behind a bluff body is steady and contains a closed recirculation region; above a critical Reynolds number $\Rec$ it loses stability through a Hopf bifurcation of a global mode \cite{Provansal1987,Jackson1987,Williamson1996}, which originates in the recirculation region and the shear layers that bound it \cite{Huerre1990,Chomaz2005,Giannetti2007}. Permeability acts on this region. As the Darcy number increases, the recirculation region first detaches from the rear of the body, then shortens and finally disappears, while the onset of shedding is delayed and eventually suppressed \cite{Bhattacharyya2006,Yu2010,Yu2011,Ledda2018}. This sequence has been reported for porous square cylinders \cite{Jue2004,Anirudh2018,Chatterjee2021}, circular cylinders \cite{Lombardi2023,Chen2025}, spheres \cite{Ciuti2021}, disks \cite{Tang2021,Huang2026} and plates \cite{Cicolin2024,Bose2025}, and experiments on porous squares have shown how the jets of bleed flow reshape the near wake \cite{Seol2023,Seol2024,Seol2026}. In solid bodies a similar stabilisation is obtained by base bleed, a small flow injected through the rear face \cite{Bearman1967,Sevilla2004,SanmiguelRojas2009,Steiros2021}.

The most general quantitative result for porous bodies is due to Ledda et al.\ \cite{Ledda2018}, who performed global stability analyses of porous rectangles of different aspect ratios. Their neutral curves collapse when the Darcy number is divided by the thickness of the body, $Da^* = K/(td)$, with $K$ the permeability, $t$ the streamwise thickness and $d$ the cross-stream width; no rectangle sheds above $Da^*_T \approx 5\times10^{-3}$, and over a wide range of permeability the onset occurs at a nearly fixed length of the recirculation region. In a rectangle, however, the bleed leaves through a flat rear face directly into the recirculation region. In bodies with inclined faces part of the bleed can leave sideways, under the separated shear layers, and whether the thickness scaling still holds in that case has not been examined.

The triangular cylinder is well suited to this question. With its apex upstream, its bleed leaves through the flat base, as in a rectangle. With its apex downstream, the same body has the same permeability, streamwise length and $Da^*$, but its bleed leaves through two inclined faces. Reversing the body also changes the forebody and the separation points, so the comparison is not a pure change of the bleed exit; the base flows are therefore examined in detail. The onset behind solid triangles is well documented \cite{Jackson1987,De2006,Ng2016,Ng2018,Prasath2014,Pinto2021,Khan2024}. For porous triangles, the author and co-workers previously computed steady flow and heat transfer at $Re \le 40$ \cite{VijaybabuTri2018}; to the best of the author's knowledge, the onset of shedding behind porous triangles has not been determined. The present study determines $\Rec$ for porous isosceles triangles with five apex angles, both orientations and four Darcy numbers, relates it to the path of the bleed through the body, and tests the thickness scaling and the recirculation-length criterion of porous rectangles \cite{Ledda2018}.

\section{Problem formulation and numerical method}
\label{sec:method}

\subsection{Configuration and governing equations}
\label{sec:config}

\begin{figure}[!t]
\centering
\includegraphics[width=0.86\textwidth]{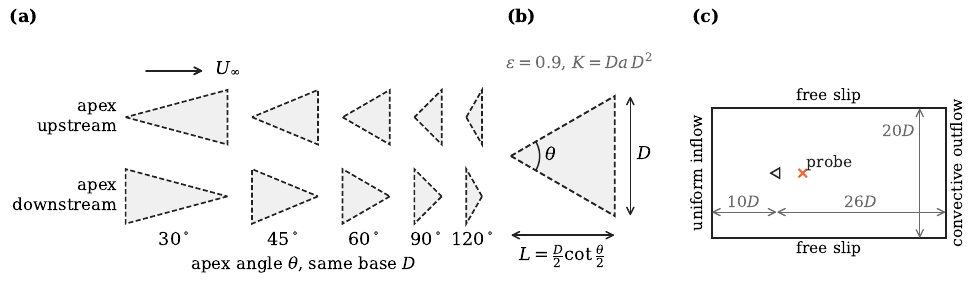}
\caption{(a) The ten bodies: five apex angles $\theta$ with the same base $D$, apex upstream and apex downstream. (b) Notation. (c) Computational domain (to scale except the body), boundary conditions and the velocity probe used to detect the onset.}
\label{fig:geometry}
\end{figure}

The body is an isosceles triangle with base $D$ and apex angle $\theta = 30^\circ$, $45^\circ$, $60^\circ$, $90^\circ$ or $120^\circ$ (Fig.~\ref{fig:geometry}). Its streamwise length $L = (D/2)\cot(\theta/2)$ decreases from $1.866D$ for $\theta = 30^\circ$ to $0.289D$ for $\theta = 120^\circ$. The base is normal to the free stream $U_\infty$, and the apex points either upstream or downstream. All quantities are scaled with $D$ and $U_\infty$: $Re = U_\infty D/\nu$, $St = fD/U_\infty$ and $C_D = 2F_x/(\rho U_\infty^2 D)$. The coordinate $x$ points downstream from the centroid of the triangle, and $x_r$ denotes the rearmost point of the body: the base when the apex points upstream and the apex when it points downstream.

The flow is incompressible, two-dimensional and laminar, and a single set of equations is solved inside and outside the porous body \cite{Bhattacharyya2006,Anirudh2018}. With $\mathbf{u}$ the superficial (volume-averaged) velocity, the generalised Darcy--Brinkman--Forchheimer model \cite{Hsu1990,Nithiarasu1997} reads
\begin{gather}
\nabla\cdot\mathbf{u} = 0,\\
\frac{\partial\mathbf{u}}{\partial t} + \nabla\cdot\left(\frac{\mathbf{u}\mathbf{u}}{\varepsilon}\right) = -\nabla(\varepsilon p) + \nu\nabla^2\mathbf{u} - \varepsilon\chi\left(\frac{\nu}{K} + \frac{F|\mathbf{u}|}{\sqrt{K}}\right)\mathbf{u},
\label{eq:dbf}
\end{gather}
where $p$ is the kinematic pressure, $\chi$ the body indicator and $\varepsilon = 1 - \chi(1 - \varepsilon_p)$ the local porosity, which equals $1$ in the fluid and the porosity $\varepsilon_p = 0.9$ of the medium inside the body. The permeability is $K = Da\,D^2$ with $Da = 10^{-6}$, $10^{-4}$, $10^{-3}$ or $10^{-2}$, and the Forchheimer coefficient follows the Ergun relation $F = 1.75/\sqrt{150\varepsilon_p^3}$ \cite{Ergun1952,Vafai1981}. The projection step operates on the product $\varepsilon p$ of the local porosity and the pressure, which is therefore continuous across the interface. The indicator varies smoothly over one cell on each side of the surface, and no interface conditions are imposed explicitly; they follow from the single-domain formulation \cite{Bhattacharyya2006}. The porosity is kept fixed because its effect at fixed $Da$ is weak \cite{Ledda2018,Bose2025}. At $Da = 10^{-6}$ the body is practically impermeable; it serves as the reference, and its critical Reynolds number is denoted $\Rez$.

\subsection{Numerical method and detection of the onset}
\label{sec:onset_method}

The equations are solved with an in-house finite-volume code on a uniform staggered Cartesian grid. Convection is discretised with a flux-limited QUICK scheme \cite{Leonard1979}, time integration uses a two-stage Heun predictor--corrector with an implicit porous resistance, and the pressure is obtained from a projection step with a variable-coefficient multigrid Poisson solver. The triangle is described by its exact signed distance, which defines the porous indicator; the solid (impermeable) triangle, used only for validation, is represented with the boundary data immersion method \cite{Weymouth2011,Maertens2015}. The domain extends $10D$ upstream and $26D$ downstream of the centroid and is $20D$ high, giving a blockage of $5\%$ (Fig.~\ref{fig:geometry}c). The inflow is uniform, the lateral boundaries are free-slip and the outflow boundary is convective. The grid has $D/\Delta x = 48$ cells across the base, so that $\sqrt{K}$ spans $1.5$ cells at $Da = 10^{-3}$ and the shortest triangle is $14$ cells long.

\begin{figure}[!t]
\centering
\includegraphics[width=0.82\textwidth]{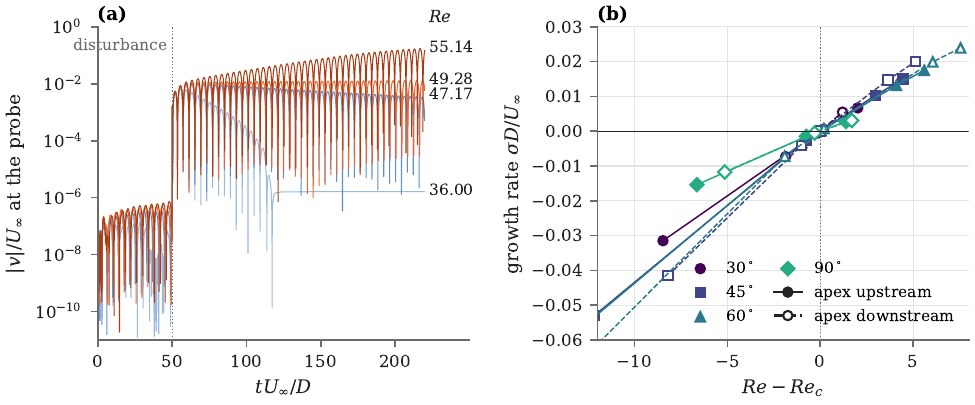}
\caption{Detection of the onset. (a) Transverse velocity at the probe for four Reynolds numbers ($\theta = 60^\circ$, apex downstream, $Da = 10^{-3}$); the perturbation is added at $tU_\infty/D = 50$. (b) Growth rate against the distance from onset for all cases at $Da = 10^{-3}$ that have an onset.}
\label{fig:detect}
\end{figure}

For each body and Reynolds number the flow starts from rest and remains symmetric about the wake axis until the symmetry is broken. At $tU_\infty/D = 50$ a small Gaussian perturbation of the transverse velocity (amplitude $0.02U_\infty$, radius $0.5D$) is added at $x_r + 1.5D$ on the axis, and its evolution is recorded by a probe of the transverse velocity $v$ at $x_r + 2.5D$ until $tU_\infty/D = 220$ (Fig.~\ref{fig:detect}a). The growth rate $\sigma$ is the slope of the logarithm of the oscillation amplitude over the cycles with $2\times10^{-3} \le |v|/U_\infty < 0.05$, or the intercept of the Stuart--Landau relation $\mathrm{d}\ln A/\mathrm{d}t = \sigma - lA^2$ when the fitted cycles reach larger amplitudes \cite{Provansal1987}. The critical Reynolds number is the root of $\sigma(Re)$, interpolated linearly between the closest damped and growing runs; near onset $\sigma$ varies almost linearly with $Re$ (Fig.~\ref{fig:detect}b). The Reynolds numbers are chosen adaptively, with at most six runs per case, and the final brackets have a median width of $2.1$. The widest bracket ($\theta = 30^\circ$, apex upstream, $Da = 10^{-3}$, from $Re = 52.00$ to $60.47$) ends at a run close to neutral: its growth rate, $\sigma = 7.9\times10^{-6}$, has a standard error of $3\%$ over $36$ fitted cycles, and both halves of the fit window and a second probe give the same sign. When no growing run is found, $\Rec$ is reported as a lower bound; the cases with $Da = 10^{-2}$ were checked with one run at $Re = 150$ and are reported as steady at that Reynolds number. The Strouhal number $St_c$ and the drag coefficient $C_{D,c}$ at onset, the latter from a control-volume momentum balance, are interpolated in the same way as $\Rec$. In every case the growing disturbance is oscillatory, so the primary instability is a Hopf bifurcation of the von K\'arm\'an type.

\subsection{Base flow, recirculation region and bleed}
\label{sec:bubble_method}

Near onset the disturbance remains small, so the velocity field at the end of the run closest to $\Rec$ is the steady base flow with a small contribution of the unstable mode. On the wake axis the streamwise velocity of the antisymmetric mode vanishes, and the recirculation region is therefore measured there, as the region of reverse flow, $u < -10^{-3}U_\infty$, nearest the body. Its upstream end $x_s$ is measured from $x_r$: $x_s > 0$ means that the recirculation region is detached from the body, and $x_s < 0$ that the reverse flow extends into the body. The length of the region is $\Delta L$, and $u_{\min}$ is the strongest reverse velocity. The bleed is quantified by the positive part of the outward normal velocity $u_n$ on lines $1.5$ cells outside each face, so that only fluid leaving the body is counted. These lines may also capture some external flow passing close to the surface, and the fluxes are therefore used to compare the cases with each other. Its integral over the base gives the outflow $Q_b$, and that over the two inclined faces the outflow $Q_s$; $Q = Q_b + Q_s$ is the total flow rate through the body, per unit span and in units of $U_\infty D$. At $Da = 10^{-6}$ these fluxes are at most $0.01$, which indicates the resolution of the measure. Since the transverse velocity of the base flow is antisymmetric about the axis, the symmetric part of $v$ isolates the unstable mode.

\subsection{Verification and validation}
\label{sec:vv}

Table~\ref{tab:vv} summarises the tests. The solver and the onset procedure were first checked on the solid equilateral triangle against Ng et al.\ \cite{Ng2016}, who also determined the onset from growth rates. The critical Reynolds numbers agree within $0.2\%$ for both orientations. At $Re = 100$ the drag agrees within $2.6\%$, and the Strouhal number is $3$--$4\%$ higher, consistent with the larger blockage of the present domain ($5\%$ against $1.7\%$). The porous model was validated against earlier lattice Boltzmann results for a porous square cylinder \cite{Anirudh2018}: the present $\Rec$ lies less than one unit above the reported bracket at both Darcy numbers, and the steady drag at $Re = 40$ differs by $0.43\%$.

\begin{table}[!t]
\centering
\caption{Verification and validation. The grid and blockage tests use the porous equilateral triangle with the apex downstream at $Da = 10^{-3}$; the time-step test was performed on the porous square with the same solver. Extrapolated values follow Celik et al.\ \cite{Celik2008}; for $\Rec$ the three grids admit no positive order of convergence, and the difference given is that between $D/\Delta x = 48$ and $64$.}
\label{tab:vv}
\footnotesize
\begin{tabular}{llrlr}
\toprule
Test & Quantity & Present & Reference & Difference \\
\midrule
Solid triangle, $\theta=60^\circ$, apex upstream & $Re_c$ & 40.49 & 40.45 (Ng et al.~\cite{Ng2016}) & $+0.10\%$ \\
Solid triangle, $\theta=60^\circ$, apex downstream & $Re_c$ & 35.96 & 35.89 (Ng et al.~\cite{Ng2016}) & $+0.19\%$ \\
\quad same, $Re=100$, apex upstream & $\overline{C_D}$ & 1.761 & 1.761 (De and Dalal~\cite{De2006}) & $+0.01\%$ \\
\quad same, $Re=100$, apex upstream & $St$ & 0.2024 & 0.1946 (Ng et al.~\cite{Ng2016}) & $+4.03\%$ \\
\quad same, $Re=100$, apex downstream & $\overline{C_D}$ & 2.108 & 2.055 (Ng et al.~\cite{Ng2016}) & $+2.58\%$ \\
\quad same, $Re=100$, apex downstream & $St$ & 0.1581 & 0.1529 (Ng et al.~\cite{Ng2016}) & $+3.42\%$ \\
\midrule
Porous square, $Da=10^{-4}$, $\varepsilon=0.933$ & $Re_c$ & 44.26 & $(43, 44]$ (\cite{Anirudh2018}) & $0.26$ above \\
Porous square, $Da=10^{-3}$, $\varepsilon=0.977$ & $Re_c$ & 42.84 & $(41, 42]$ (\cite{Anirudh2018}) & $0.84$ above \\
Porous square, $Da=10^{-3}$, $Re=40$, steady & $C_D$ & 1.825 & 1.817 (\cite{Anirudh2018}) & $+0.43\%$ \\
\midrule
Grid, $D/\Delta x = 32, 48, 64$ & $Re_c$ & \multicolumn{2}{l}{48.90, 49.04, 49.17; no asymptotic order} & $-0.27\%$ \\
\quad same & $St_c$ & \multicolumn{2}{l}{0.1247, 0.1256, 0.1261; extrapolated 0.1276} & $-1.60\%$ \\
\quad same & $C_{D,c}$ & \multicolumn{2}{l}{1.548, 1.539, 1.534; extrapolated 1.521} & $+1.14\%$ \\
Blockage, $H = 20D$ against $40D$ & $Re_c$ & 49.04 & 49.40 & $-0.73\%$ \\
Time step, $\Delta t/2$ (porous square) & $Re_c$, $St_c$ & \multicolumn{2}{l}{change of $Re_c$ 0.01\%, of $St_c$ 0.31\%} & \\
\midrule
$Da=10^{-6}$ against the impermeable body & $Re_c$ & \multicolumn{2}{l}{all $\theta$, both orientations} & $-6.6$ to $-2.5\%$ \\
\bottomrule
\end{tabular}
\end{table}

On three grids, $D/\Delta x = 32$, $48$ and $64$, $\Rec$ changes monotonically but by nearly equal amounts between successive grids, so no positive order of convergence fits the three values and no extrapolation is attempted \cite{Celik2008}. On the production grid $\Rec$ differs from that on the finest grid by $0.27\%$. Doubling the domain height to $40D$ changes $\Rec$ by $0.73\%$, and halving the time step, tested on the porous square, changes it by $0.01\%$. The Strouhal number and the drag are more sensitive to the blockage ($+3.5\%$ and $+3.9\%$) and are therefore used only to compare the present cases with each other. The body at $Da = 10^{-6}$ becomes unstable $2.5$--$3.8\%$ below the solid one ($6.6\%$ for the shortest triangle), because the smoothed interface makes it effectively one cell larger. All porous cases share this interface, so the effect of permeability is always measured relative to $Da = 10^{-6}$.

\section{Results and discussion}
\label{sec:results}

\subsection{Critical Reynolds number}
\label{sec:rec}

\begin{figure}[!t]
\centering
\includegraphics[width=0.76\textwidth]{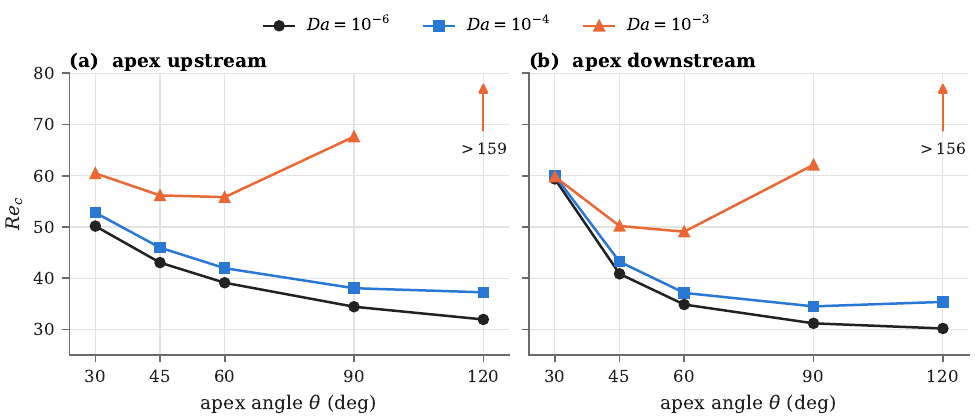}
\caption{Critical Reynolds number against the apex angle. The arrows mark the $120^\circ$ triangles at $Da = 10^{-3}$, which remain steady up to the largest Reynolds number computed. At $Da = 10^{-2}$ every body is steady at $Re = 150$.}
\label{fig:rec}
\end{figure}

Figure~\ref{fig:rec} shows the critical Reynolds number as a function of the apex angle, and Table~\ref{tab:onset} lists the values. For the reference bodies at $Da = 10^{-6}$, $\Rez$ decreases as the triangle becomes blunter, from $50.17$ at $\theta = 30^\circ$ to $31.95$ at $\theta = 120^\circ$ with the apex upstream, and from $59.37$ to $30.19$ with the apex downstream. Permeability delays the onset in every case, and the delay generally increases with the Darcy number and the apex angle. At $Da = 10^{-4}$ the increase of $\Rec$ ranges from $5.2\%$ at $\theta = 30^\circ$ to $16.6\%$ at $\theta = 120^\circ$ with the apex upstream, and from $1.1\%$ to $17.2\%$ with the apex downstream. At $Da = 10^{-3}$ the increase for $\theta \le 90^\circ$ is $20.5$--$96.4\%$ with the apex upstream and $0.7$--$99.2\%$ with the apex downstream. The $120^\circ$ triangles at $Da = 10^{-3}$ do not shed up to $Re = 159$ (apex upstream) and remain steady up to $Re = 156$ (apex downstream), and at $Da = 10^{-2}$ none of the ten bodies sheds at $Re = 150$.

\begin{table}[!t]
\centering
\caption{Critical Reynolds number, Strouhal number and drag coefficient at onset. $\Rez$ is the critical Reynolds number at $Da = 10^{-6}$ for the same body; $Da^* = K/(LD)$. Lower bounds denote cases without onset up to the largest Reynolds number computed; at $Da = 10^{-2}$ a single run at $Re = 150$ was performed (Section~\ref{sec:onset_method}). $St_c$ and $C_{D,c}$ carry the blockage bias discussed in Section~\ref{sec:vv}.}
\label{tab:onset}
\footnotesize
\begin{tabular}{llll rrrr rrrr}
\toprule
 & & & & \multicolumn{4}{c}{apex upstream} & \multicolumn{4}{c}{apex downstream} \\
\cmidrule(lr){5-8}\cmidrule(lr){9-12}
$\theta$ & $L/D$ & $Da$ & $Da^*$ & $Re_c$ & $Re_c/Re_c^0$ & $St_c$ & $C_{D,c}$ & $Re_c$ & $Re_c/Re_c^0$ & $St_c$ & $C_{D,c}$ \\
\midrule
$30^\circ$ & 1.866 & $10^{-6}$ & $5.36\times10^{-7}$ & 50.17 & 1.000 & 0.1299 & 1.386 & 59.37 & 1.000 & 0.1059 & 1.525 \\
 &  & $10^{-4}$ & $5.36\times10^{-5}$ & 52.79 & 1.052 & 0.1358 & 1.319 & 60.02 & 1.011 & 0.1085 & 1.498 \\
 &  & $10^{-3}$ & $5.36\times10^{-4}$ & 60.47 & 1.205 & 0.1478 & 1.200 & 59.80 & 1.007 & 0.1141 & 1.504 \\
 &  & $10^{-2}$ & $5.36\times10^{-3}$ & \multicolumn{4}{c}{steady at $Re = 150$} & \multicolumn{4}{c}{steady at $Re = 150$} \\
\addlinespace
$45^\circ$ & 1.207 & $10^{-6}$ & $8.28\times10^{-7}$ & 43.04 & 1.000 & 0.1280 & 1.488 & 40.85 & 1.000 & 0.1042 & 1.747 \\
 &  & $10^{-4}$ & $8.28\times10^{-5}$ & 45.97 & 1.068 & 0.1347 & 1.401 & 43.22 & 1.058 & 0.1091 & 1.664 \\
 &  & $10^{-3}$ & $8.28\times10^{-4}$ & 56.16 & 1.305 & 0.1488 & 1.237 & 50.19 & 1.229 & 0.1197 & 1.551 \\
 &  & $10^{-2}$ & $8.28\times10^{-3}$ & \multicolumn{4}{c}{steady at $Re = 150$} & \multicolumn{4}{c}{steady at $Re = 150$} \\
\addlinespace
$60^\circ$ & 0.866 & $10^{-6}$ & $1.15\times10^{-6}$ & 39.12 & 1.000 & 0.1246 & 1.584 & 34.86 & 1.000 & 0.1061 & 1.862 \\
 &  & $10^{-4}$ & $1.15\times10^{-4}$ & 41.96 & 1.073 & 0.1318 & 1.483 & 37.14 & 1.065 & 0.1115 & 1.762 \\
 &  & $10^{-3}$ & $1.15\times10^{-3}$ & 55.82 & 1.427 & 0.1485 & 1.260 & 49.08 & 1.408 & 0.1256 & 1.538 \\
 &  & $10^{-2}$ & $1.15\times10^{-2}$ & \multicolumn{4}{c}{steady at $Re = 150$} & \multicolumn{4}{c}{steady at $Re = 150$} \\
\addlinespace
$90^\circ$ & 0.500 & $10^{-6}$ & $2.00\times10^{-6}$ & 34.43 & 1.000 & 0.1177 & 1.752 & 31.19 & 1.000 & 0.1076 & 1.967 \\
 &  & $10^{-4}$ & $2.00\times10^{-4}$ & 38.05 & 1.105 & 0.1258 & 1.610 & 34.50 & 1.106 & 0.1143 & 1.820 \\
 &  & $10^{-3}$ & $2.00\times10^{-3}$ & 67.64 & 1.964 & 0.1489 & 1.226 & 62.14 & 1.992 & 0.1356 & 1.392 \\
 &  & $10^{-2}$ & $2.00\times10^{-2}$ & \multicolumn{4}{c}{steady at $Re = 150$} & \multicolumn{4}{c}{steady at $Re = 150$} \\
\addlinespace
$120^\circ$ & 0.289 & $10^{-6}$ & $3.46\times10^{-6}$ & 31.95 & 1.000 & 0.1126 & 1.874 & 30.19 & 1.000 & 0.1067 & 2.018 \\
 &  & $10^{-4}$ & $3.46\times10^{-4}$ & 37.25 & 1.166 & 0.1230 & 1.666 & 35.38 & 1.172 & 0.1166 & 1.788 \\
 &  & $10^{-3}$ & $3.46\times10^{-3}$ & $>159$ & $>4.98$ & -- & -- & $>156$ & $>5.17$ & -- & -- \\
 &  & $10^{-2}$ & $3.46\times10^{-2}$ & \multicolumn{4}{c}{steady at $Re = 150$} & \multicolumn{4}{c}{steady at $Re = 150$} \\
\bottomrule
\end{tabular}
\end{table}

The stronger delay of the blunt triangles is consistent with Darcy's law: the bleed rate is inversely proportional to the length of the path through the body, and $L$ decreases by a factor of $6.5$ from $\theta = 30^\circ$ to $120^\circ$. The slender triangle with the apex downstream is the exception. Its critical Reynolds number is nearly independent of the permeability, $\Rec = 59.37$, $60.02$ and $59.80$ at $Da = 10^{-6}$, $10^{-4}$ and $10^{-3}$, a change of at most $1.1\%$ that is also not monotonic in $Da$. The same body with the apex upstream is delayed by $20.5\%$ at $Da = 10^{-3}$, although both configurations have the same permeability, length and $Da^*$. The base flow and the bleed are examined next to explain this difference.

\subsection{Base flow and path of the bleed}
\label{sec:bubble}

\begin{figure}[!t]
\centering
\includegraphics[width=0.82\textwidth]{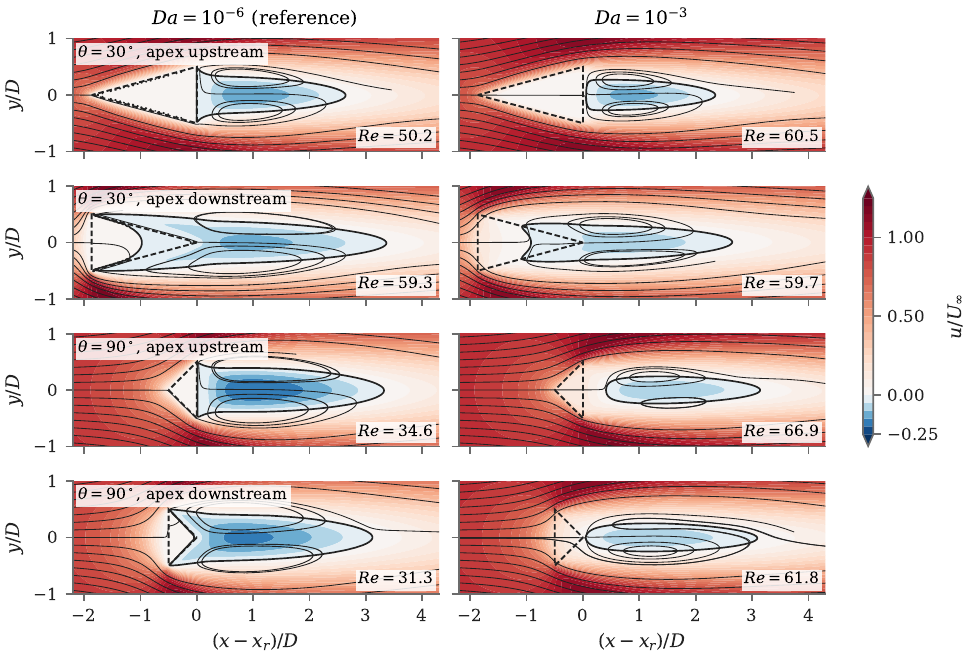}
\caption{Streamwise velocity and streamlines of the base flow at onset, plotted from the rearmost point $x_r$ of each body. The solid black contour is $u = 0$ and encloses the reverse flow (blue); the porous body is outlined with a dashed line.}
\label{fig:baseflow}
\end{figure}

\begin{figure}[!t]
\centering
\includegraphics[width=0.76\textwidth]{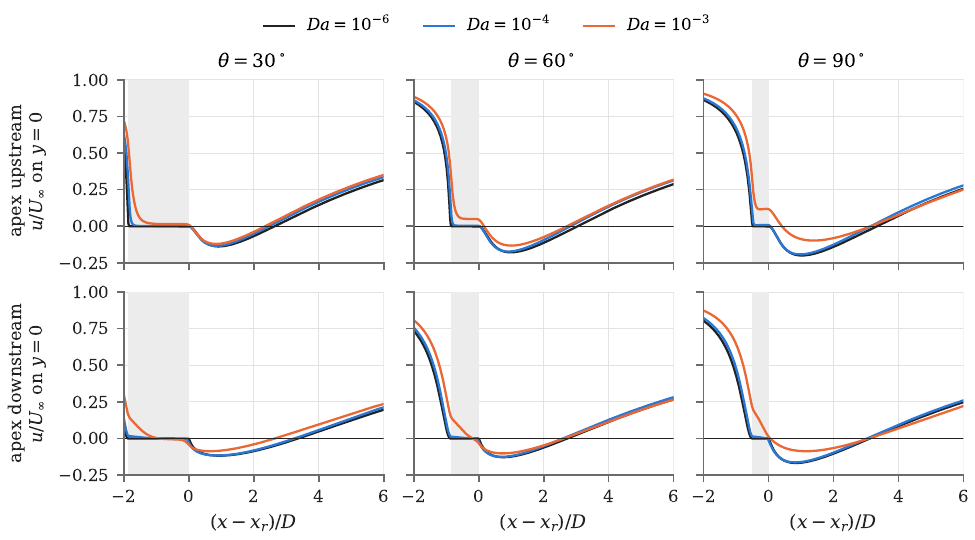}
\caption{Streamwise velocity on the wake axis at onset, from the rearmost point $x_r$ of the body; the shaded band marks the body. Reverse flow corresponds to $u < 0$.}
\label{fig:centreline}
\end{figure}

Figure~\ref{fig:baseflow} shows the base flow at onset for the $30^\circ$ and $90^\circ$ triangles, which bracket the range of behaviour, Fig.~\ref{fig:centreline} the streamwise velocity on the wake axis, and Table~\ref{tab:base} the measures of the recirculation region for all cases. At $Da = 10^{-6}$ the recirculation regions resemble those of solid bodies. With the apex upstream the region is attached to the flat base; with the apex downstream the flow separates at the front corners, and the reverse flow covers the inclined faces up to the apex.

\begin{table}[!t]
\centering
\caption{Base flow at onset: upstream end $x_s$ of the reverse flow measured from $x_r$ ($x_s < 0$: reverse flow inside the body), length $\Delta L$ of the recirculation region and strongest reverse velocity $u_{\min}$ on the wake axis (lengths in $D$, velocities in $U_\infty$); outflow from the body through the base, $Q_b$, and through the two inclined faces, $Q_s$ (in $U_\infty D$). Values at $Da = 10^{-6}$ indicate the resolution of $Q_b$ and $Q_s$.}
\label{tab:base}
\footnotesize
\begin{tabular}{ll rrrrr rrrrr}
\toprule
 & & \multicolumn{5}{c}{apex upstream} & \multicolumn{5}{c}{apex downstream} \\
\cmidrule(lr){3-7}\cmidrule(lr){8-12}
$\theta$ & $Da$ & $x_s$ & $\Delta L$ & $u_{\min}$ & $Q_b$ & $Q_s$ & $x_s$ & $\Delta L$ & $u_{\min}$ & $Q_b$ & $Q_s$ \\
\midrule
$30^\circ$ & $10^{-6}$ & 0.06 & 2.56 & $-$0.138 & 0.001 & 0.009 & 0.00 & 3.33 & $-$0.117 & 0.000 & 0.008 \\
 & $10^{-4}$ & 0.03 & 2.42 & $-$0.134 & 0.007 & 0.013 & $-$0.15 & 3.37 & $-$0.117 & 0.000 & 0.069 \\
 & $10^{-3}$ & 0.08 & 2.25 & $-$0.121 & 0.039 & 0.012 & $-$0.88 & 3.50 & $-$0.087 & 0.000 & 0.273 \\
\addlinespace
$45^\circ$ & $10^{-6}$ & 0.05 & 2.77 & $-$0.163 & 0.001 & 0.004 & 0.00 & 2.69 & $-$0.113 & 0.000 & 0.007 \\
 & $10^{-4}$ & 0.05 & 2.58 & $-$0.156 & 0.008 & 0.006 & $-$0.11 & 2.65 & $-$0.110 & 0.000 & 0.059 \\
 & $10^{-3}$ & 0.11 & 2.40 & $-$0.131 & 0.061 & 0.001 & $-$0.36 & 2.81 & $-$0.094 & 0.000 & 0.263 \\
\addlinespace
$60^\circ$ & $10^{-6}$ & 0.06 & 2.96 & $-$0.178 & 0.000 & 0.002 & 0.00 & 2.71 & $-$0.128 & 0.000 & 0.005 \\
 & $10^{-4}$ & 0.06 & 2.75 & $-$0.173 & 0.010 & 0.002 & $-$0.09 & 2.67 & $-$0.126 & 0.000 & 0.055 \\
 & $10^{-3}$ & 0.18 & 2.52 & $-$0.132 & 0.090 & 0.000 & $-$0.15 & 2.75 & $-$0.102 & 0.000 & 0.273 \\
\addlinespace
$90^\circ$ & $10^{-6}$ & 0.05 & 3.25 & $-$0.200 & 0.000 & 0.000 & 0.01 & 3.08 & $-$0.168 & 0.000 & 0.003 \\
 & $10^{-4}$ & 0.07 & 3.04 & $-$0.192 & 0.018 & 0.000 & $-$0.03 & 3.04 & $-$0.163 & 0.000 & 0.052 \\
 & $10^{-3}$ & 0.43 & 2.69 & $-$0.098 & 0.186 & 0.000 & 0.07 & 3.00 & $-$0.087 & 0.000 & 0.337 \\
\addlinespace
$120^\circ$ & $10^{-6}$ & 0.04 & 3.48 & $-$0.215 & 0.000 & 0.000 & 0.01 & 3.37 & $-$0.194 & 0.000 & 0.001 \\
 & $10^{-4}$ & 0.10 & 3.21 & $-$0.197 & 0.033 & 0.000 & 0.01 & 3.25 & $-$0.181 & 0.000 & 0.059 \\
 & $10^{-3}$ & \multicolumn{5}{c}{no reverse flow at $Re=159$ ($u_{\min}=0.096$)} & \multicolumn{5}{c}{no reverse flow at $Re=156$ ($u_{\min}=0.069$)} \\
\bottomrule
\end{tabular}
\end{table}

With the apex upstream, permeability modifies the recirculation region in the manner known from base bleed \cite{Bearman1967,SanmiguelRojas2009}: the region detaches from the base, weakens and shortens. At $Da = 10^{-6}$ the reverse flow already begins $0.05$--$0.06D$ behind the base, two to three cells, because of the smoothed interface; at $Da = 10^{-3}$ this gap grows to $0.18D$ for $\theta = 60^\circ$ and $0.43D$ for $\theta = 90^\circ$, and it is occupied by fluid that has passed through the body (Fig.~\ref{fig:centreline}, top row). For the slender triangles the gap changes by less than three cells and is not resolved. For $\theta = 90^\circ$, $u_{\min}$ changes from $-0.200$ to $-0.098$, and the region is $2.69D$ long against $3.25D$ at $Da = 10^{-6}$, even at the higher Reynolds number of onset.

With the apex downstream the response is different. Instead of detaching, the recirculation region moves upstream into the body. At $Da = 10^{-3}$ the reverse flow begins $0.88D$ inside the $30^\circ$ triangle and $0.36D$ inside the $45^\circ$ one (Fig.~\ref{fig:baseflow}, second row, and Fig.~\ref{fig:centreline}, bottom row). The region shifts forward as a whole and keeps its length: for the $30^\circ$ triangle $\Delta L$ is $3.33D$ at $Da = 10^{-6}$ and $3.50D$ at $Da = 10^{-3}$, at almost the same Reynolds number. A similar penetration of the recirculation region into a permeable body has been reported for porous spheres \cite{Ciuti2021}. Only the blunt $90^\circ$ triangle at $Da = 10^{-3}$ shows a small gap, $0.07D$. At $Da = 10^{-2}$ and $Re = 150$ no body has reverse flow on the axis, and the same holds for the $120^\circ$ triangles at $Da = 10^{-3}$ up to the largest Reynolds number computed. In all cases computed here, wakes without reverse flow on the axis were stable. This is not a general rule: Ledda et al.\ \cite{Ledda2018} found globally unstable wakes without a recirculation region behind porous rectangles at higher Reynolds numbers.

\begin{figure}[!t]
\centering
\includegraphics[width=0.80\textwidth]{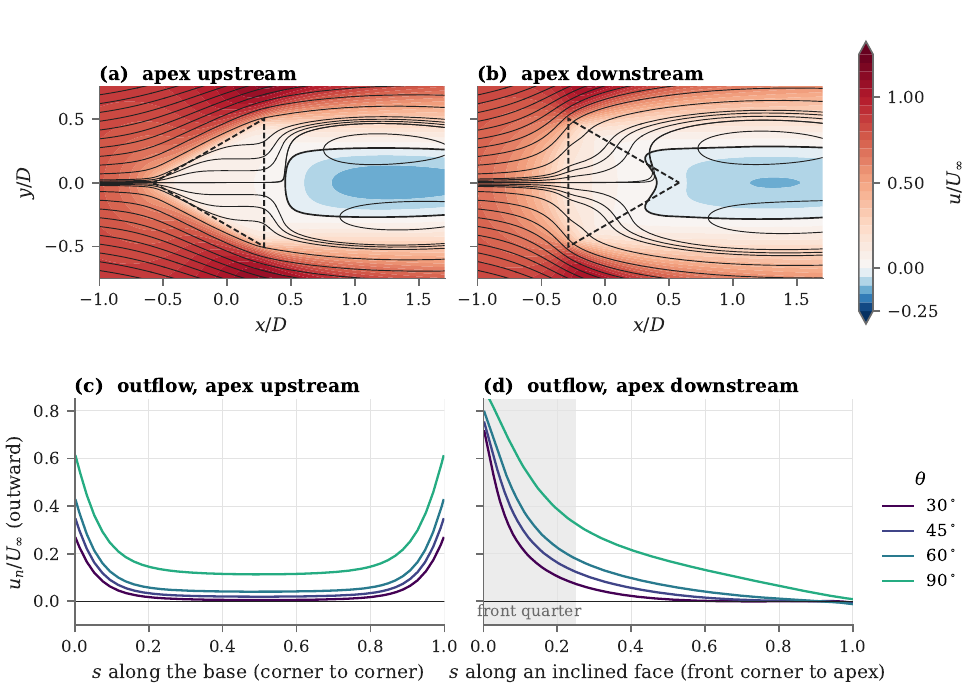}
\caption{Bleed flow through the body. (a, b) Streamlines through and around the $60^\circ$ triangle at $Da = 10^{-3}$ at onset; contours of $u$ as in Fig.~\ref{fig:baseflow}. (c) Outward normal velocity along the base, apex upstream. (d) The same along an inclined face, apex downstream, from the front corner ($s = 0$) to the apex ($s = 1$). All at $Da = 10^{-3}$ and onset.}
\label{fig:bleed}
\end{figure}

The two responses are associated with different paths of the bleed (Fig.~\ref{fig:bleed}). With the apex upstream the fluid enters through the two inclined faces and leaves through the base. The outflow is concentrated towards the rear corners ($91\%$ to $68\%$ of the base outflow passes through the outer halves of the base for $\theta = 30^\circ$ to $90^\circ$), but all of it enters the region between the body and the recirculation region. The streamlines in Fig.~\ref{fig:bleed}(a) turn towards the axis and meet the reverse flow, which explains the detachment of the recirculation region from the base. The flow rate is small and increases with $\theta$, from $Q_b = 0.039U_\infty D$ at $\theta = 30^\circ$ to $0.186U_\infty D$ at $\theta = 90^\circ$, because the path through the body becomes shorter.

With the apex downstream the flat base faces the stream and admits considerably more fluid, $Q_s = 0.26$--$0.34U_\infty D$ for $\theta = 30^\circ$ to $90^\circ$, which is $1.8$ to $5.4$ times the total flow through the same body with the apex upstream. This flow rate depends only weakly on $\theta$, which indicates that most of the fluid does not traverse the length of the body. The outward velocity in Fig.~\ref{fig:bleed}(d) is largest just downstream of the front corner and decreases towards the apex; between $88\%$ ($\theta = 30^\circ$) and $58\%$ ($\theta = 90^\circ$) of the outflow through an inclined face leaves within the quarter of the face adjacent to the front corner. This part of the face lies beneath the separated shear layer. The streamlines in Fig.~\ref{fig:bleed}(b) show that this fluid is carried along the shear layers, outside the contour $u = 0$, past the recirculation region rather than into it. Little bleed reaches the rear of the body, and for the slender triangles it is insufficient to oppose the reverse flow of the wake, which then enters the body from behind.

\subsection{Scaling of the onset shift}
\label{sec:counts}

\begin{figure}[!t]
\centering
\includegraphics[width=0.96\textwidth]{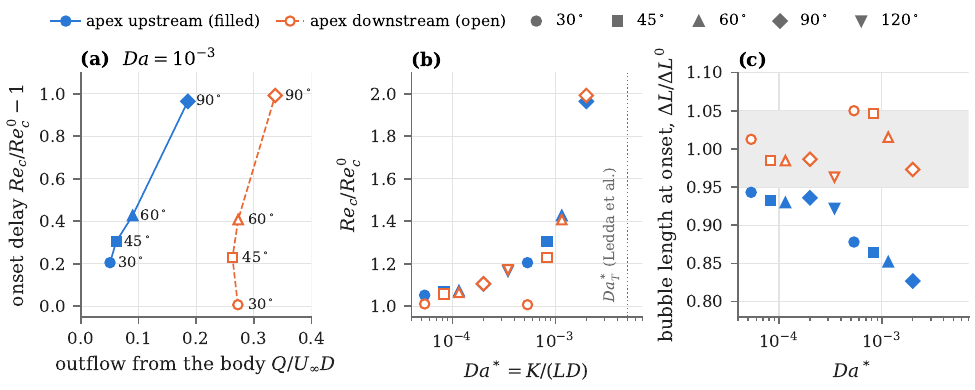}
\caption{Effect of the bleed on the onset. (a) Delay of the onset against the total flow rate through the body at $Da = 10^{-3}$. (b) Onset shift against $Da^* = K/(LD)$ at $Da = 10^{-4}$ and $10^{-3}$; the dotted line is the suppression threshold of porous rectangles \cite{Ledda2018}. (c) Length of the recirculation region at onset relative to that at $Da = 10^{-6}$; the shaded band is $\pm5\%$. Filled symbols: apex upstream; open symbols: apex downstream; the symbol shape denotes the apex angle.}
\label{fig:counts}
\end{figure}

If the exit location of the bleed matters, the total flow rate through the body should be a poor predictor of the delay. Figure~\ref{fig:counts}(a) plots the delay, $\Rec/\Rez - 1$, against the total flow rate $Q$ at $Da = 10^{-3}$. The two orientations form separate families. With the apex upstream the delay is $4.0$ to $5.2$ times the flow rate for all apex angles. With the apex downstream the same ratio is between $0.03$ and $2.9$; the $30^\circ$ triangle passes $0.273U_\infty D$ through its body with almost no delay. The difference between the orientations decreases for the blunt bodies, in which a larger share of the side bleed leaves far from the front corners.

The thickness scaling of Ledda et al.\ \cite{Ledda2018} is based on the flow that crosses the body, which by Darcy's law scales with $K/t$. For a triangle the natural thickness is the streamwise length $L$, so that $Da^* = Da\,D/L$, which ranges from $5.4\times10^{-5}$ to $3.5\times10^{-4}$ at $Da = 10^{-4}$. Figure~\ref{fig:counts}(b) shows the onset shift $\Rec/\Rez$ against $Da^*$. With the apex upstream, the points for all apex angles and both Darcy numbers fall close to a single rising curve. With the apex downstream, the blunt triangles follow the same curve: for $\theta \ge 60^\circ$ the two orientations agree within $1.4\%$ at both Darcy numbers in every case with an onset (the $120^\circ$ triangles at $Da = 10^{-3}$ have none in either orientation), although at $Da = 10^{-3}$ the apex-downstream bodies pass $1.8$ to $3.0$ times more fluid. The additional fluid that leaves near the front corners therefore appears to contribute little to the delay. Only the slender triangles with the apex downstream fall below the curve, by $16.4\%$ for $\theta = 30^\circ$ and $5.8\%$ for $\theta = 45^\circ$ at $Da = 10^{-3}$. These are the bodies in which the bleed leaves almost entirely near the front corners and whose inclined faces are long enough to contain the recirculation region. The data are also consistent with the suppression threshold of rectangles, $Da^*_T \approx 5\times10^{-3}$: all bodies with $Da^* > 5\times10^{-3}$ are steady at $Re = 150$, and the $120^\circ$ triangles at $Da^* = 3.5\times10^{-3}$ remain steady up to $Re \approx 156$--$159$.

The second criterion of Ledda et al., onset at a fixed length of the recirculation region, applies only in one orientation (Fig.~\ref{fig:counts}c). With the apex downstream, the length at onset remains within about $5\%$ of the reference for every apex angle, even though $\Rec$ doubles for the $90^\circ$ triangle. With the apex upstream the region at onset is $12$--$17\%$ shorter than the reference at $Da = 10^{-3}$; in this orientation the region is detached from the body and its length alone does not determine the onset. The thickness scaling thus describes the magnitude of the onset shift, whereas the length criterion holds only when the recirculation region remains attached to the body.

\subsection{Unstable mode, frequency and drag}
\label{sec:mode}

\begin{figure}[!t]
\centering
\includegraphics[width=0.80\textwidth]{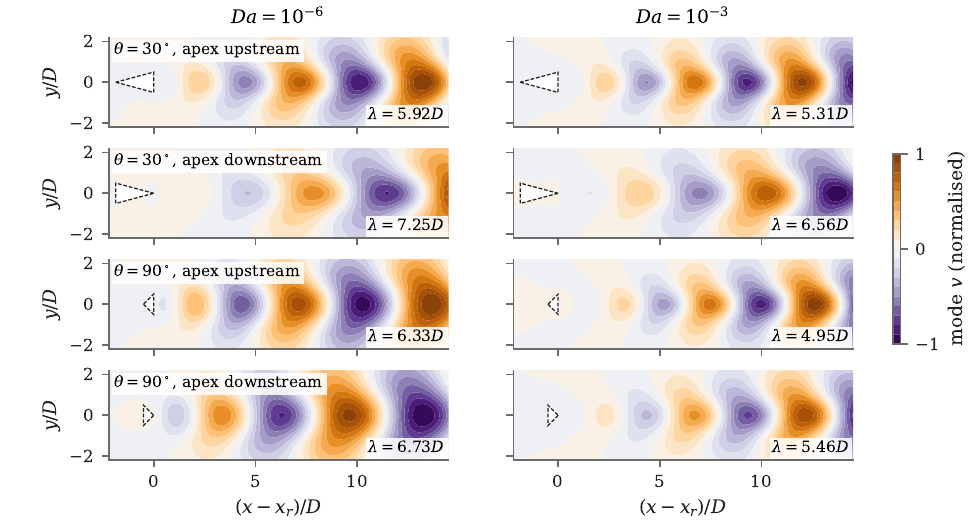}
\caption{Unstable mode at onset: transverse velocity symmetric about the wake axis, normalised by its maximum (arbitrary phase), and its wavelength $\lambda$ on the axis.}
\label{fig:mode}
\end{figure}

\begin{figure}[!t]
\centering
\includegraphics[width=0.76\textwidth]{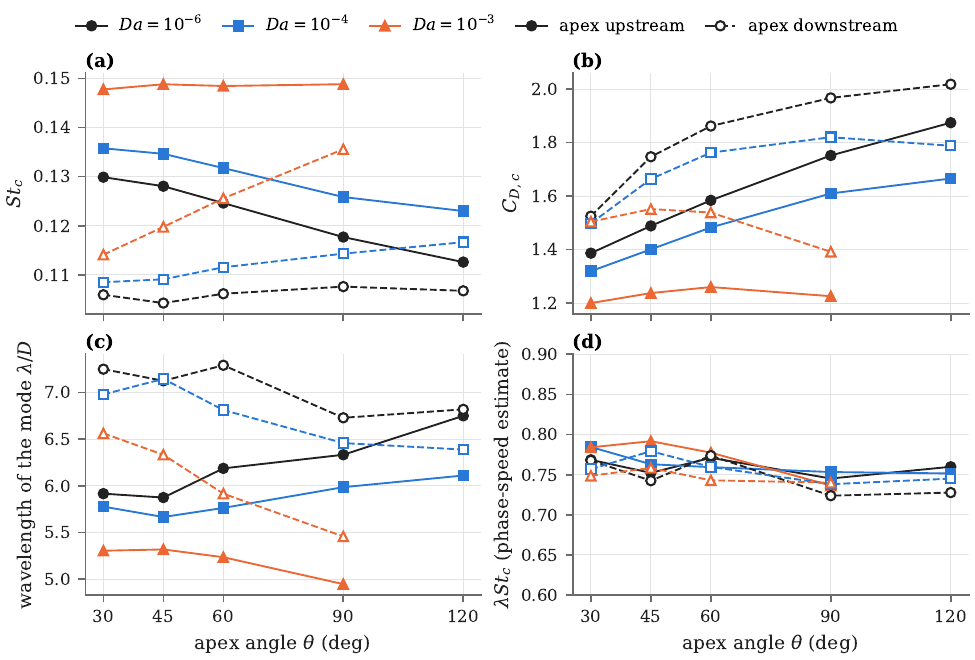}
\caption{(a) Strouhal number, (b) drag coefficient, (c) wavelength of the unstable mode and (d) product of wavelength and frequency, all at onset. Solid lines and filled symbols: apex upstream; dashed lines and open symbols: apex downstream.}
\label{fig:stcd}
\end{figure}

In every case the unstable mode is the antisymmetric wave of the von K\'arm\'an street, which grows downstream of the recirculation region (Fig.~\ref{fig:mode}). Permeability shortens the wave: for the $90^\circ$ triangle with the apex upstream, the wavelength on the axis decreases from $6.33D$ at $Da = 10^{-6}$ to $4.95D$ at $Da = 10^{-3}$, while the frequency increases. The Strouhal number at onset is higher for the porous bodies in all cases (Fig.~\ref{fig:stcd}a). Because the onset Reynolds numbers differ, this is an association between the two states rather than an effect at fixed Reynolds number. With the apex upstream at $Da = 10^{-3}$ the Strouhal number becomes nearly independent of the shape, $0.1478$ to $0.1489$. The product of wavelength and frequency, an estimate of the phase speed of the wave, lies between $0.72$ and $0.79U_\infty$ for all $28$ cases with an onset (Fig.~\ref{fig:stcd}d). The higher frequency of the porous wakes is thus associated mainly with a shorter spacing of the vortices rather than with faster convection. The drag at onset is lower than at $Da = 10^{-6}$ in every case; at $Da = 10^{-3}$ it lies between $1.200$ and $1.260$ for all bodies with the apex upstream.

\subsection{Discussion}
\label{sec:meaning}

The results suggest that, within the range studied, the delay of the onset depends mainly on the part of the bleed that crosses the body and enters the recirculation region. For blunt porous bodies the onset shift may therefore be estimated from the permeability and the streamwise length alone, whereas the flow rate through a body is not a reliable indicator of its stabilising effect. Measures based only on the open area may require the same caution when the body is thick and has inclined faces, because the open area determines how much fluid enters, while the shape determines where it leaves.

These conclusions are subject to the limitations of the study. The simulations are two-dimensional, which is appropriate near the primary onset, below the three-dimensional instabilities of triangular wakes \cite{Ng2018}. The porosity was fixed at $0.9$, and the grid study was performed for the equilateral triangle; the slender triangle has the sharpest corners and the $120^\circ$ triangle is resolved by only $14$ cells in the streamwise direction. The base flows were compared at their respective critical Reynolds numbers, so that permeability and Reynolds number change together, and the proposed mechanism is inferred from the base flow; a structural sensitivity analysis \cite{Giannetti2007} would quantify directly how each part of the bleed affects the growth rate.

\section{Conclusions}
\label{sec:conclusions}

The onset of vortex shedding behind porous isosceles triangles was determined for apex angles from $30^\circ$ to $120^\circ$, both orientations, Darcy numbers from $10^{-6}$ to $10^{-2}$ and a porosity of $0.9$. Permeability delays the onset in every case, and the delay increases with the apex angle; at $Da = 10^{-3}$ the $120^\circ$ triangles remain steady up to the largest Reynolds number computed, and at $Da = 10^{-2}$ all triangles are steady at $Re = 150$. With the apex upstream, the bleed leaves through the base and detaches, weakens and shortens the recirculation region, as base bleed does. With the apex downstream, more fluid passes through the body, but most of it leaves near the front corners and is carried along the shear layers, past the recirculation region, which moves into the body and keeps its length; the onset of the slender $30^\circ$ triangle is almost unaffected by the permeability. The total flow rate through the body therefore does not predict the delay. With the Darcy number based on the streamwise length, the onset shifts of both orientations agree closely for apex angles of $60^\circ$ and above wherever an onset was found, which extends the thickness scaling of porous rectangles to triangles, whereas the criterion of onset at a fixed length of the recirculation region holds only with the apex downstream. The exit location of the bleed, and not only its flow rate, thus influences the effect of permeability on the onset.

\section*{Data availability}
The data that support the findings of this study are available from the corresponding author upon reasonable request.

\bibliographystyle{elsarticle-num}
\bibliography{references}

\end{document}